# Spatially Resolved Photoluminescence and Binding-Configuration Heterogeneity of Aryl-Functionalized (7,5) Single-Walled Carbon Nanotubes

Fedor Maksimov[1,2], Taishan Yin[3], Zhongjie Huang[3], Alexander Chernov[1,2]

[1] Russian Quantum Center, Bolshoy Boulevard 30, bld. 1, Skolkovo, Moscow 121205, Russia
[2] Moscow Institute of Physics and Technology, Institutskiy per. 9, Dolgoprudny, Moscow Region 141701, Russia
[3] State Key Laboratory of Advanced Fiber Materials, College of Materials Science and Engineering, Donghua University, Shanghai 201620, China

## Abstract

Covalent $sp^3$ functionalization of semiconducting single-walled carbon nanotubes (SWCNTs) with aryl groups creates localized exciton traps that red-shift and brighten their intrinsic near-infrared (NIR) photoluminescence (PL). However, both the degree of functionalization and the covalent binding configuration vary substantially from nanotube to nanotube, while in ensemble spectra the defect bands overlap with intrinsic dark-exciton phonon sidebands ($X_1$) and residual chirality co-species. Here, we apply room-temperature, scanning micro-photoluminescence (μ-PL) mapping combined with constrained pseudo-Voigt spectral decomposition to resolve the local structural and optical heterogeneity of 4-nitrophenyl-functionalized, polymer-sorted (7,5) SWCNTs deposited on gold. Relative to the (7,5) $E_{11}$ transition (median 1047–1050 nm), we resolve two spatially decoupled defect bands, namely, $E_{11}^{*}$ (median shift $\Delta E = 144$ meV, 10–90% range 130–157 meV) and $E_{11}^{**}$ ($\Delta E = 186$ meV, 173–201 meV), arising from distinct aryl binding configurations on the hexagonal carbon lattice. Spatial correlation analysis separates these defect states from a distinct emission band at 1129–1148 nm and its accompanying $X_1$ sideband (~1306 nm, $\Delta E \approx 139$ meV), assigned to minority (7,6) co-species. Statistical comparison with a pristine (7,5) reference demonstrates that while 47% of $E_{11}^{*}$ shifts overlap the intrinsic $X_1$ window (130–145 meV), requiring an intensity threshold ($S_{fit}^{*}/S_{E11} > 0.15$) to confirm functionalization, the $E_{11}^{**}$ band does not overlap this window and serves as a robust structural marker of covalent bonding. Applying a quantitative multi-parameter screening criterion based on chirality purity, configuration selectivity, linewidth, and sideband-corrected defect-to-$E_{11}$ emission ratio ($R_{corr}$), we classify four distinct local emission regimes and isolate a single diffraction-limited (7,5) emitter on gold at 1197.8 nm (FWHM = 25 meV, $R_{corr}^{*} \approx 4.6$, fractional defect emission ≈ 82%). These results establish a transferable spectroscopic framework linking local defect binding configuration to exciton trapping efficiency in room-temperature NIR quantum emitters.

## 1. Introduction

Covalent $sp^3$ functionalization of semiconducting single-walled carbon nanotubes (SWCNTs) introduces localized exciton traps that red-shift their intrinsic near-infrared (NIR) emission by 100–300 meV below the mobile $E_{11}$ exciton and often substantially enhance photoluminescence (PL) brightness by suppressing diffusive quenching [1, 2]. Such $sp^3$ defects operate as room-temperature single-photon sources [3, 4], with emission energies governed by nanotube chirality, the electronic nature of the attached substituent, and the specific covalent binding configuration of the aryl adduct on the curved $sp^2$ carbon lattice [4–7]. In aryl-functionalized SWCNTs, two binding configurations typically dominate the optical response, giving rise to a shallower defect band denoted $E_{11}^{*}$ and a deeper, more strongly red-shifted band denoted $E_{11}^{**}$ [5, 6].

These molecularly defined quantum defects are attractive building blocks for integrated quantum photonics [8]: unlike most solid-state single-photon emitters, they operate at room temperature [3, 9], and solution processing enables deterministic deposition onto diverse substrates, including metallic surfaces and photonic or plasmonic nanocavities, for Purcell-enhanced emission [10, 11]. Through chirality selection and substituent design, defect emission can be tuned across the near- and short-wave infrared and is most commonly targeted to the 1.1–1.6 μm spectral window, which encompasses the optical fiber telecommunication bands, coincides with the transparency window of silicon photonics [10], and overlaps the NIR-II biological imaging window [12].

Exploiting $sp^3$-functionalized SWCNTs in photonic architectures, however, requires resolving both spectroscopic overlap and microscale structural heterogeneity. First, the intrinsic K-momentum dark-exciton phonon sideband ($X_1$) lies approximately 130–145 meV below $E_{11}$ [13, 14], directly overlapping the $E_{11}^{*}$ defect region, while even polymer-sorted dispersions retain trace neighboring chiralities whose $E_{11}$ transitions and phonon sidebands span the defect emission window [15, 16]. Spatially resolved μ-PL mapping overcomes this spectral congestion through spatial correlation: spectral components originating from the same nanotube species exhibit colocalized intensity distributions, whereas transitions from minority co-species form spatially distinct hotspots. Second, ensemble spectroscopy averages over wide nanotube-to-nanotube variations in defect density and covalent binding configuration, masking both the local distribution of binding configurations and the efficiency of exciton trapping at isolated defects. Moreover, the binding configuration is sensitive to reaction conditions: for aryl-functionalized (6,5) SWCNTs, the $E_{11}^{**}$ band, rarely observed for most chiralities, appeared only after the nanotubes were coated with silica in an alkaline medium [17].

The aim of this work is to establish a quantitative, spatially resolved spectroscopic framework for mapping the local heterogeneity of defect binding configurations and steady-state exciton trapping in 4-nitrophenyl-functionalized (7,5) SWCNTs (f-(7,5)) deposited on gold. Gold substrates are selected to eliminate NIR substrate luminescence background while directly probing emitter optical stability on a metallic platform relevant to plasmonic nanocavity integration [11]. By combining scanning μ-PL mapping with constrained pseudo-Voigt spectral decomposition and benchmarking against a pristine (7,5) reference, we disentangle the $E_{11}^{*}$ and $E_{11}^{**}$ binding configurations from intrinsic $X_1$ sidebands and residual (7,6) co-species, classify the resulting local emission regimes, and derive transferable quantitative screening criteria for identifying isolated, narrowband NIR defect emitters.

## 2. Experimental

### 2.1. Sample Preparation

Functionalized SWCNTs were synthesized via a scalable diazonium reaction [18]. Raw SWCNT powder (SG65i, Sigma-Aldrich), 4-nitrobenzenediazonium tetrafluoroborate (NBD), and $[Fe(CN)_6]^{4-}$ were combined in deionized water at a molar ratio of $[C]:[NBD]:[Fe(CN)_6]^{4-}=700:1:2.5$ and stirred for 30 min at room temperature in the dark. The reacted powder was thoroughly washed with deionized water and dried at 60 °C. Functionalized (7,5) SWCNTs were selectively extracted from this powder into toluene using poly(9,9-di-n-octylfluorene-2,7-diyl) (PFO) via probe sonication and centrifugation, following established conjugated-polymer sorting protocols [16, 19]. Pristine (7,5) reference nanotubes were isolated by aqueous two-phase extraction (ATPE) [20, 21]. Both pristine (7,5) and f-(7,5) dispersions were drop-cast onto gold substrates prior to optical characterization. PL spectra of both dispersions are shown in Supplementary Figure S1.

## 2.2. Micro-Photoluminescence Spectroscopy and Mapping

Room-temperature PL measurements were performed on a home-built micro-photoluminescence (μ-PL) setup. Optical excitation was provided by a continuous-wave He–Ne laser at 632.8 nm (Thorlabs HNL050LB), which is nearly resonant with the $E_{22}$ transition of (7,5) SWCNTs [15]. The excitation beam was focused onto the sample to a diffraction-limited spot of ~1 μm diameter using a 100× NIR objective (Mitutoyo Plan Apo NIR HR, NA = 0.7), and emitted PL was collected in reflection geometry through the same objective. Sample positioning and scanning were controlled by a piezoelectric stage (Mad City Labs Nano-T225). Collected emission was dispersed by a grating spectrometer (HORIBA Jobin Yvon iHR320) equipped with a liquid-nitrogen-cooled InGaAs array detector (Symphony II). High-signal point spectra were recorded at 200 μW incident power with a 20 s integration time, whereas scanning μ-PL spectral maps of f-(7,5) were acquired at 400 μW with a 1 s integration time per pixel.

## 2.3. Spectral Decomposition

Raw spectra underwent background subtraction and median-filter removal of cosmic-ray spikes. All spectra were converted to the photon energy scale (E) with the Jacobian correction $I(E) \propto I(\lambda) \cdot \lambda^2$ [22], so that integrated band areas are proportional to the number of emitted photons in each band. Within the 972–1440 nm (0.861–1.276 eV) fit window, a linear baseline drawn between the window edges was subtracted, and the spectra were fitted by robust nonlinear least squares with bounded parameters using an eight-component pseudo-Voigt model:

$$I(E) = \sum_{k=1}^{8} A_k \left[\alpha_k L(E; E_k, \Gamma_k) + (1 - \alpha_k) G(E; E_k, \Gamma_k)\right] \qquad (1)$$

where $A_k$, $E_k$, $\Gamma_k$, and $\alpha_k \in [0, 1]$ denote the peak amplitude, transition energy, full width at half maximum (FWHM), and Lorentzian mixing fraction of component k, respectively. The peak-normalized Lorentzian (L) and Gaussian (G) profiles of identical FWHM are defined as:

$$L(E; E_k, \Gamma_k) = \frac{(\Gamma_k/2)^2}{(E - E_k)^2 + (\Gamma_k/2)^2}, \qquad G(E; E_k, \Gamma_k) = \exp\left[-4\ln 2 \, \frac{(E - E_k)^2}{\Gamma_k^2}\right] \qquad (2)$$

The integrated band area $S_k$ used for quantitative intensity-ratio analysis is evaluated analytically from the fitted parameters as:

$$S_k = \int_{-\infty}^{\infty} I_k(E) \, dE = A_k \Gamma_k \left[\frac{\pi}{2} \alpha_k + \frac{1}{2} \sqrt{\frac{\pi}{\ln 2}} \, (1 - \alpha_k)\right] \qquad (3)$$

The eight spectral components and their bounded center-wavelength intervals are: (1) (6,5) $E_{11}$ (985–1006 nm, included to prevent high-energy wing leakage; it is detected in only ~3% of spectra and is omitted from Table S1); (2) (7,5) $E_{11}$ (1035–1062 nm); (3) the low-energy red shoulder of (7,5) $E_{11}$ (1068–1110 nm); (4) (7,6) $E_{11}$ (1125–1160 nm, FWHM limited to 45 meV, i.e. to a free-exciton linewidth); (5) the low-energy red shoulder of (7,6) $E_{11}$ (1150–1200 nm); (6) (7,5) $E_{11}^{*}$ (1165–1235 nm); (7) (7,5) $E_{11}^{**}$ (1220–1285 nm); and (8) the (7,6) $X_1$ phonon sideband (1280–1345 nm). Because the intrinsic (7,5) $X_1$ sideband overlaps the $E_{11}^{*}$ energy window, it cannot be independently resolved in single-spectrum fits and is absorbed into the fitted $E_{11}^{*}$ component (corrected for in Section 3.4, Eq. (5)). Throughout, the integrated (7,5) $E_{11}$ emission $S_{E11}$ is the sum of the areas of the (7,5) $E_{11}$ line and its red shoulder.

The pseudo-Voigt formulation captures both homogeneous broadening (Lorentzian, governed by room-temperature exciton–phonon dephasing) and inhomogeneous broadening (Gaussian, arising from local dielectric fluctuations and multi-nanotube averaging within the ~1 μm focus). Accordingly, $\alpha_k$ was left free for the three $E_{11}$ transitions, whereas for the weaker shoulder, defect, and sideband components it was fixed to a predominantly Gaussian shape ($\alpha = 0.4$ for both red shoulders, 0.2 for $E_{11}^{*}$, and 0.25 for $E_{11}^{**}$ and the (7,6) $X_1$ sideband). Fixing $\alpha_k$ for these bands reflects the heightened sensitivity of spatially localized defect excitons to local electrostatic and structural disorder and avoids parameter degeneracy between width and line shape for weak peaks. Describing the low-energy tails of the $E_{11}$ lines via explicit shoulder components allows every band to retain a symmetric profile.

Inequality constraints enforced the energy ordering of adjacent bands ($E_{11}^{**}$ at least 15 meV below $E_{11}^{*}$), and the (7,6) $X_1$ sideband was constrained to lie at least 110 meV below (7,6) $E_{11}$. The (7,6) $X_1$ component was retained only at pixels where the (7,6) $E_{11}$ amplitude exceeded $5\sigma$, where $\sigma$ is the noise level of the spectrum, estimated robustly from its point-to-point (second-difference) fluctuations, and the (7,6) red shoulder only where, in addition, the (7,6) $E_{11}$ amplitude exceeded that of (7,5) $E_{11}$, i.e. at (7,6)-dominated sites; otherwise, the spectrum was refitted without them. Across all components, a band was classified as detected when $A_k > 5\sigma$. The median ratio of fit residual RMS to $\sigma$ was 1.6–1.9 across the three mapped regions.

## 3. Results and Discussion

### 3.1. Representative PL Spectra of Pristine and Functionalized (7,5) SWCNTs

Figure 1 displays four representative room-temperature PL spectra on gold: the bottom trace corresponds to the pristine (7,5) reference, whereas the three upper traces were recorded at distinct locations on the f-(7,5) sample and illustrate the three characteristic local spectral regimes. Vertical dashed lines indicate the fitted transition wavelengths of (7,5) $E_{11}$ (1048 nm), (7,6) $E_{11}$ (1136 nm), (7,5) $E_{11}^{*}$ (1197 nm), and (7,5) $E_{11}^{**}$ (1244 nm). Because the ~1 μm excitation focus probes only a small number of nanotubes at low defect density, individual point spectra directly reflect local variations in defect count, covalent binding configuration, and co-species presence.

The pristine (7,5) reference spectrum exhibits a main $E_{11}$ peak at 1053 nm accompanied by a low-energy shoulder near 1090 nm and a trace (7,6) $E_{11}$ band at 1132 nm. The ~5 nm red-shift of pristine (7,5) $E_{11}$ relative to f-(7,5) (1047–1050 nm) arises from the different local dielectric environments of the surfactant-wrapped ATPE reference versus the PFO-wrapped f-(7,5) nanotubes rather than functionalization-induced blue-shifting [17, 23]. Above 1150 nm, the pristine spectrum shows only a weak, broad band centered near 1190 nm ($\Delta E \approx 135$ meV below $E_{11}$) with an integrated area of ~4% of $S_{E11}$. This energy shift matches the intrinsic K-momentum dark-exciton phonon sideband ($X_1$) [13, 14]. A second pristine point spectrum gives $X_1/S_{E11} = 0.06$ at the same shift, and we take the intrinsic sideband fraction $R_{X1} = S_{X1}/S_{E11} \approx 0.05$. Because the reference is surfactant-wrapped rather than PFO-wrapped, $R_{X1}$ serves only as an approximate baseline; the threefold margin of the $E_{11}^{*}$ threshold (Section 3.4) allows for environment-dependent changes of the $X_1$ intensity. Near 1244 nm, both pristine spectra show at most a weak band of ~1% of $S_{E11}$.

The second spectrum (red trace) is dominated by a sharp $E_{11}^{*}$ band at 1197.8 nm (FWHM = 25 meV, $\Delta E \approx 146$ meV below the median (7,5) $E_{11}$ at 1050 nm), while the parent (7,5) $E_{11}$ band is suppressed to the noise level (amplitude $\approx 3\sigma$, below the $5\sigma$ detection threshold). Mobile excitons photogenerated along the nanotube segment diffuse to and are efficiently trapped by the localized $sp^3$ defect prior to radiative or nonradiative free-exciton decay [1, 24]. The integrated $E_{11}^{*}$ area reaches 4.6–5.0 times $S_{E11}$ (4.6 from the fit and 4.95 by direct numerical integration over 1170–1230 nm and 1020–1110 nm); because the $E_{11}$ line is so weak, this ratio is uncertain by ~10%. About 82% of the total (7,5) emission at this site therefore originates from the localized defect state, in stark contrast to the ~4–6% intrinsic $X_1$ contribution in pristine (7,5).

The third spectrum (purple trace) displays (7,5) $E_{11}$ at 1048 nm together with a single defect band at 1244 nm ($\Delta E \approx 186$ meV, area ~0.5 of $S_{E11}$) and no detectable $E_{11}^{*}$ band. The observation of distinct spatial locations exhibiting exclusively $E_{11}^{*}$ or exclusively $E_{11}^{**}$ provides local evidence that the two bands arise from structurally distinct covalent binding configurations of the 4-nitrophenyl group on the (7,5) lattice [5, 6] rather than vibronic replicas of a single defect state.

The top spectrum (green trace) is dominated by a strong (7,6) $E_{11}$ band at 1134 nm, with only weak (7,5) $E_{11}$ emission at 1047 nm. Although weak (7,6) emission is present across much of the film (Section 3.2), spectra dominated by (7,6) appear only at isolated spots where (7,6) nanotubes dominate the excitation volume; at such sites, the low-energy wing of the intense (7,6) $E_{11}$ transition masks the weak (7,5) defect bands unless full spectral decomposition, including a red shoulder of (7,6) $E_{11}$, is applied.

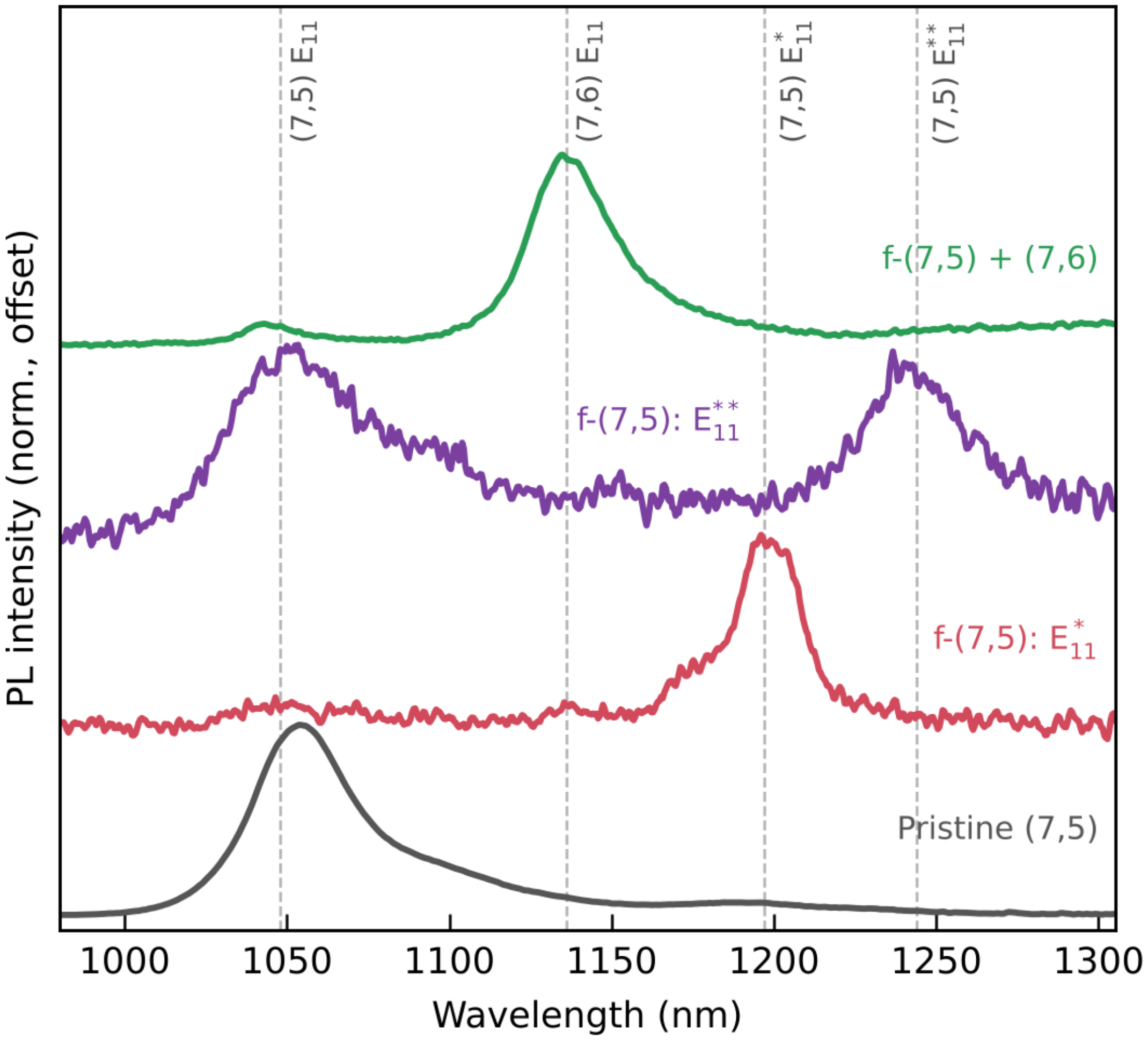

**Figure 1.** Representative room-temperature μ-PL spectra on gold under 632.8 nm excitation, background-subtracted, Jacobian-corrected to the energy scale, normalized to the maximum in the 1000–1300 nm window, and vertically offset. Bottom to top: pristine (7,5) reference (200 μW, 20 s); f-(7,5) site dominated by a narrow $E_{11}^{*}$ band; f-(7,5) site exhibiting an isolated $E_{11}^{**}$ band; and f-(7,5) site containing a (7,6) co-species nanotube (all f-(7,5) spectra: 400 μW, 1 s). Vertical dashed lines denote the fitted peak positions of (7,5) $E_{11}$ (1048 nm), (7,6) $E_{11}$ (1136 nm), (7,5) $E_{11}^{*}$ (1197 nm), and (7,5) $E_{11}^{**}$ (1244 nm).

### 3.2. Large-Area μ-PL Mapping and Spatial Heterogeneity of Binding Configurations

Figure 2 presents a large-area μ-PL map ($35 \times 35$ $\mu m^2$, 0.5 μm step, 5,041 spectra) of the f-(7,5) film on gold. The integrated (7,5) $E_{11}$ intensity map (Fig. 2a) shows bright diffraction-limited hotspots superimposed on a continuous, weaker background; (7,5) $E_{11}$ is detected at essentially all mapped pixels within 1047–1053 nm (median 1050 nm). The fitted (7,5) $E_{11}^{*}$ (median 1196 nm, $\Delta E \approx 144$ meV) and $E_{11}^{**}$ (median 1247 nm, $\Delta E \approx 186$ meV) components are detected at 93% and 84% of pixels, respectively (Figs. 2c, d); because the $E_{11}^{*}$ component also absorbs the intrinsic $X_1$ sideband (Section 2.3), its detection alone does not establish functionalization (Section 3.4). Both defect bands spatially correlate with the (7,5) $E_{11}$ emission (Spearman $\rho = 0.66$ and 0.50), and at the brightest 2% of pixels their mean intensities are ~3.7 and ~3.1 times the map average, as expected for bands originating from the (7,5) nanotubes themselves rather than from a co-species.

Crucially, however, the relative intensity of $E_{11}^{*}$ versus $E_{11}^{**}$ varies markedly across the map, revealing pronounced microscale heterogeneity of binding configurations. At Spot i (183.5, 113.5 μm; Fig. 2e), (7,5) $E_{11}$ (1049 nm) is accompanied by $E_{11}^{*}$ at 1204 nm (~12% of $S_{E11}$) with no detectable $E_{11}^{**}$. Conversely, at Spot iii (157, 123 μm; Fig. 2g), the ratio is inverted: $E_{11}^{**}$ at 1249 nm reaches ~16% of $S_{E11}$, about 1.6 times the $E_{11}^{*}$ contribution (~10%). This spatial decoupling confirms that the two covalent binding configurations are not formed in a fixed stoichiometric ratio on every nanotube, but instead occur independently across different nanotubes and micro-regions despite identical bulk reaction conditions.

In contrast to the (7,5)-correlated defect bands, an emission band centered near 1139 nm (1129–1148 nm) exhibits distinct spatial behavior, forming isolated bright hotspots (Fig. 2b) such as Spot ii (165.5, 114.5 μm; Fig. 2f). At these hotspots, the 1139 nm band exceeds (7,5) $E_{11}$ several-fold, whereas across the 187 pixels where it dominates, the (7,5) $E_{11}$ intensity is only ~0.5 times its map average. Outside the hotspots, the band is weak but detected in most pixels (88% of the map, median area ratio to (7,5) $E_{11}$ of 0.16), indicating that the corresponding nanotubes are dispersed throughout the film at a low level and concentrated in a few bright spots. Three spectroscopic criteria rule out assignment to a (7,5) defect or vibronic state: (i) its peak position does not track shifts in (7,5) $E_{11}$; (ii) its linewidth (~30 meV at the hotspots) is characteristic of a free $E_{11}$ exciton rather than a broadened defect ensemble, and its ~90 meV separation from (7,5) $E_{11}$ is significantly smaller than that of aryl $sp^3$ defects; and (iii) no intrinsic (7,5) vibronic sideband exists at ~90 meV [13, 14], nor could a sideband exceed its parent $E_{11}$ transition several-fold. Consistent with the trace peak in the pristine reference and near-resonant $E_{22}$ excitation at 632.8 nm [15], this band is assigned to the $E_{11}$ transition of residual (7,6) SWCNTs.

A further weak emission band at 1306 nm ($\Delta E \approx 139$ meV below (7,6) $E_{11}$) reaches its maximum intensity at the (7,6) hotspots (Fig. 2f). Across the 60 brightest (7,6) pixels, its integrated area tracks (7,6) $E_{11}$ at a nearly constant ratio (interquartile range 0.09–0.17, median 0.14), comparable to the $X_1$ fraction of the pristine (7,5) reference (0.06–0.10 of the $E_{11}$ line), and this fraction is uncorrelated with the local degree of (7,5) functionalization (Spearman $\rho \approx 0.0$); moreover, across the 200 brightest (7,6) pixels its area correlates more strongly with (7,6) $E_{11}$ ($\rho = 0.52$) than with (7,5) $E_{11}^{*}$ ($\rho = 0.25$). We therefore assign the 1306 nm band to the intrinsic $X_1$ phonon sideband of (7,6) SWCNTs; its slightly higher fraction leaves room for a minor (7,6) defect contribution. Explicitly incorporating this band into Eq. (1) is essential: omitting it causes the fitting routine to misattribute the 1306 nm intensity to a strongly red-shifted (7,5) $E_{11}^{**}$ state.

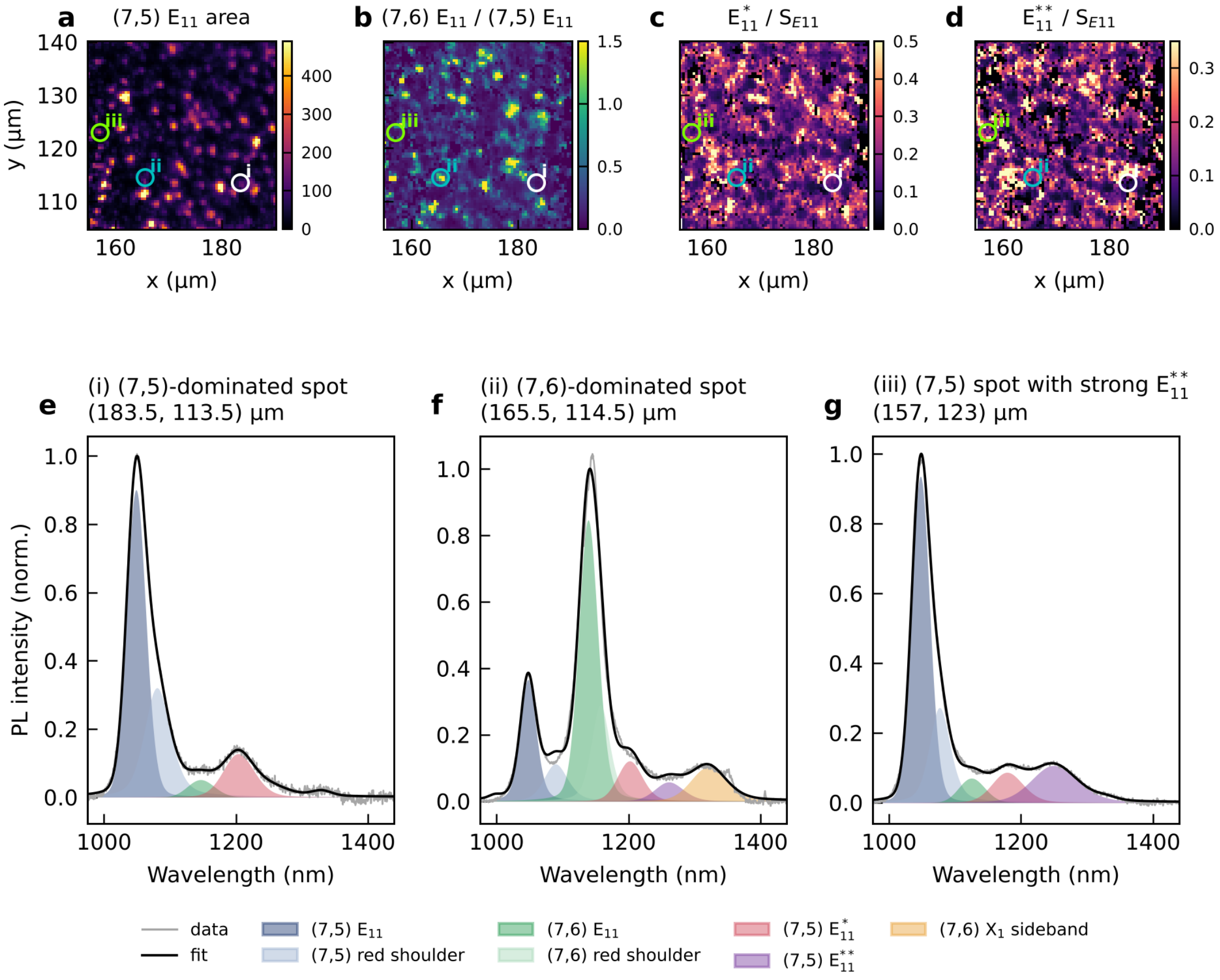

**Figure 2.** Large-area scanning μ-PL map of f-(7,5) on gold ($35 \times 35\ \mu m^2$, 0.5 μm step, 632.8 nm, 400 μW). (a) Integrated area of the (7,5) $E_{11}$ band. (b–d) Integrated area ratios (7,6) $E_{11}$ / (7,5) $E_{11}$, $E_{11}^{*}$ / $S_{E11}$, and $E_{11}^{**}$ / $S_{E11}$ ($S_{E11}$ = (7,5) $E_{11}$ line + red shoulder); components with amplitude below $5\sigma$ are set to zero. (e–g) Pseudo-Voigt spectral decompositions of representative pixels marked in (a–d): (i) a (7,5)-dominated spot with $E_{11}^{*} > E_{11}^{**}$, (ii) a spatially distinct (7,6)-dominated hotspot with its $X_1$ sideband, and (iii) a (7,5) spot exhibiting an inverted binding-configuration ratio ($E_{11}^{**} > E_{11}^{*}$).

### 3.3. Isolation of Individual f-(7,5) Emitters in Low-Density Regions

To resolve isolated emitters, we mapped a low-density region of the f-(7,5) sample ($9 \times 10\ \mu m^2$, 0.3 μm step, 1,054 spectra; Fig. 3), where individual emitting sites stand out against a background. Here, (7,5) $E_{11}$ is detected at 68% of pixels, whereas defect emission appears only at sparse, spatially localized sites ($E_{11}^{*}$ at 5% and $E_{11}^{**}$ at 2.5% of pixels).

The most prominent emitter (Spot i; Fig. 3c) corresponds to the dominant $E_{11}^{*}$ spectrum introduced in Fig. 1: a single narrow defect band at 1197.8 nm (FWHM = 25 meV) confined to a diffraction-limited spot (Fig. 3b), with an integrated area ratio $S_{fit}^{*}/S_{E11} \approx 4.6$ and negligible (7,6) or $E_{11}^{**}$ contribution. Such strong suppression of mobile $E_{11}$ emission combined with narrowband single-configuration defect emission directly on gold indicates efficient exciton trapping by a single isolated $sp^3$ defect [3, 9, 24]. By contrast, Spot ii (Fig. 3d) displays strong (7,5) $E_{11}$ and (7,6) $E_{11}$ emission with only weak defect signal, demonstrating that different chiralities can coexist within a single diffraction-limited focus even at low surface coverage and underscoring the necessity of spectral decomposition for reliable site screening. A complementary map of a denser region ($6 \times 6$ $\mu m^2$, 441 spectra), capturing both a bright f-(7,5) cluster and a (7,6) nanotube with its $X_1$ sideband, is provided in Supplementary Figure S2.

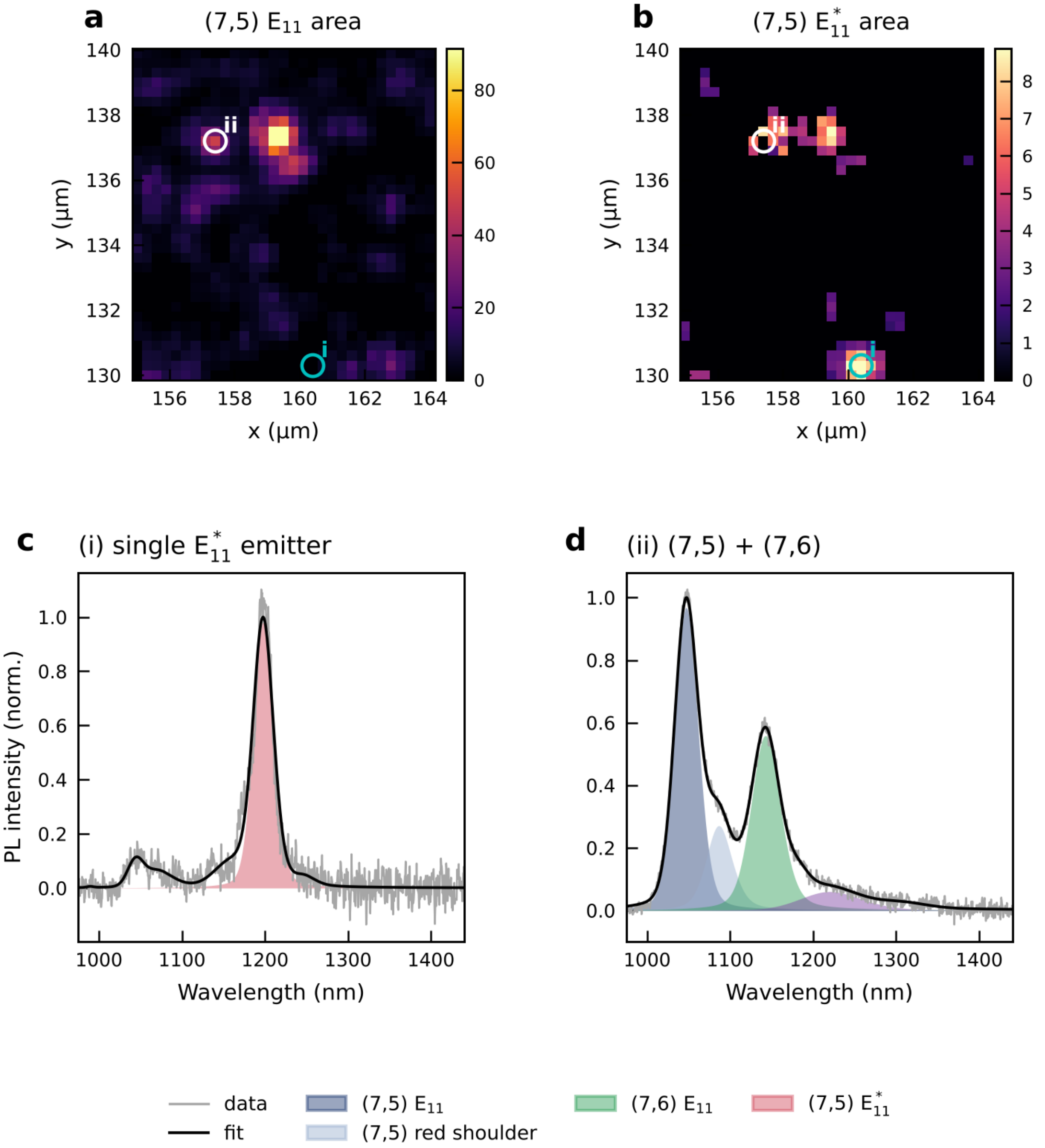

**Figure 3.** Spatially resolved μ-PL map of a low-density region of f-(7,5) on gold ($9 \times 10$ $\mu m^2$, 0.3 μm step). (a, b) Integrated areas of (7,5) $E_{11}$ and (7,5) $E_{11}^{*}$. (c, d) Decomposed spectra of the marked sites: (i) an isolated, diffraction-limited $E_{11}^{*}$ emitter at 1197.8 nm (FWHM = 25 meV, $R_{corr}^{*} \approx 4.6$); (ii) a colocalized site exhibiting both (7,5) and (7,6) $E_{11}$ emission with only weak defect signal.

### 3.4. Statistical Assignment, Exciton Trapping Formalism, and Quantitative Screening Criteria

Figure 4 compiles the spectral parameters extracted from all 6,536 decomposed spectra across the three mapped regions (Figs. 2, 3, and S2); region-resolved medians and detection fractions are summarized in Table S1.

Figure 4a compares the red-shift distributions ($\Delta E = E_{11} - E_{band}$) of the low-energy bands relative to the parent $E_{11}$ transition of the same chirality against the intrinsic $X_1$ phonon sideband window (130–145 meV [13, 14], shaded gray). The (7,6) $X_1$ sideband (detected in 35% of all pixels) provides an internal reference measured on the identical gold substrate: its shift is centered at 139 meV (10–90% range 125–155 meV), within the expected $X_1$ band. Against this benchmark, the two (7,5) defect states exhibit fundamentally different diagnostic utility:

**$E_{11}^{**}$ as a robust structural marker:** The (7,5) $E_{11}^{**}$ shift distribution (detected in 68% of pixels) is centered at 186 meV (10–90% range 173–201 meV), with no shift below 154 meV and hence no overlap with the $X_1$ window. Because the pristine reference shows only ~1% of $S_{E11}$ near this position, $E_{11}^{**}$ emission exceeding ~5% of $S_{E11}$ constitutes a robust spectroscopic signature of covalent $sp^3$ functionalization. This band corresponds to the $E_{11}^{*-}$ emission assigned to the ortho-L30 binding configuration [5, 6]; its shift is ~20 meV smaller than that of the $E_{11}^{*-}$ band reported at ~1270 nm for PFO-wrapped (7,5) in toluene [5], which may reflect the different substituent and the dielectric environment of a dry film on gold.

**$E_{11}^{*}$ overlap with intrinsic $X_1$:** The (7,5) $E_{11}^{*}$ distribution (detected in 77% of pixels) is centered at 144 meV (10–90% range 130–157 meV), consistent with the ortho-L90 binding configuration assigned to $E_{11}^{*}$ [5, 6]. However, 47% of all detected $E_{11}^{*}$ shifts fall inside the 130–145 meV $X_1$ window. Consequently, transition energy alone cannot distinguish weak $E_{11}^{*}$ functionalization from the intrinsic $X_1$ phonon sideband. Across the full dataset, the total $E_{11}^{**}$ intensity is ≈0.64 of that of $E_{11}^{*}$ (about two-thirds), indicating a moderate global preference for the $E_{11}^{*}$ configuration despite the strong local inversions observed in Fig. 2.

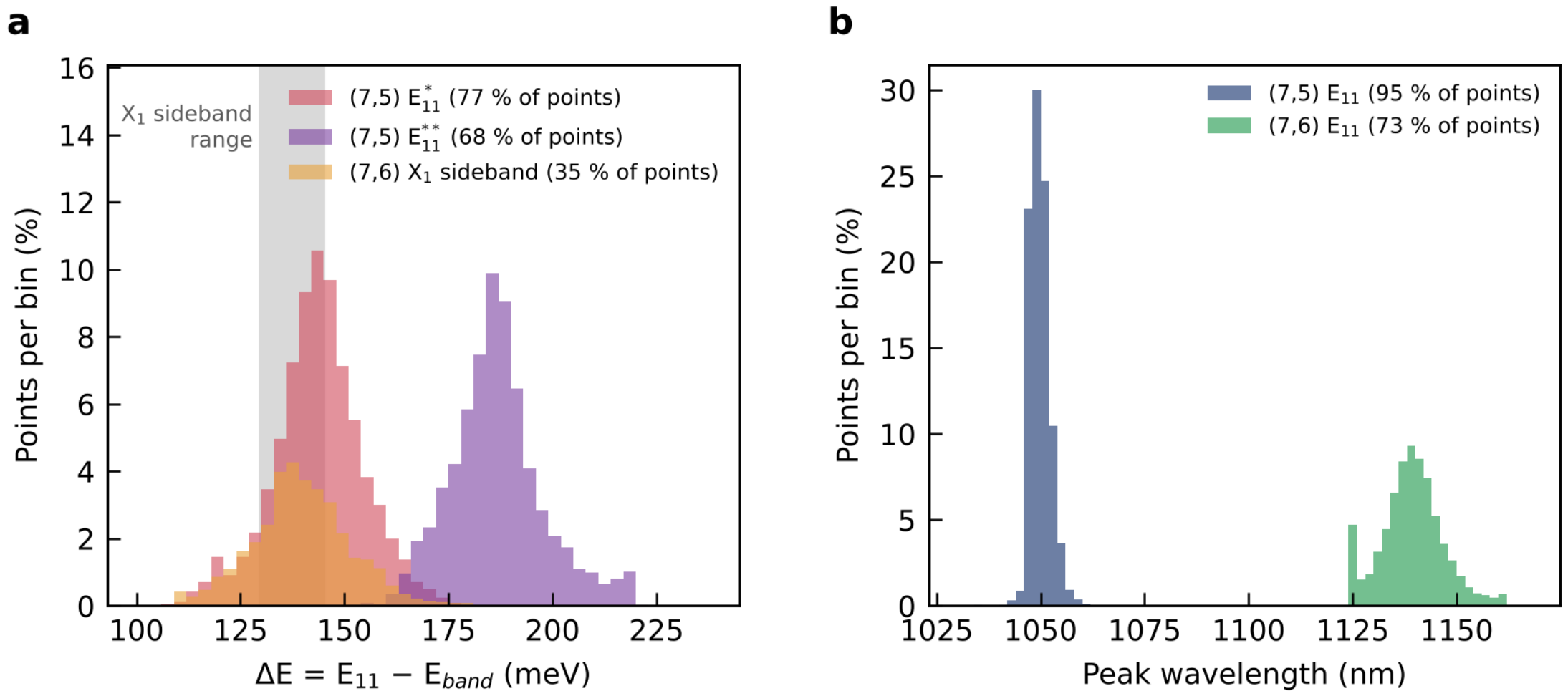

**Figure 4.** Statistical analysis of all 6,536 decomposed spectra across the three mapped regions (Figs. 2, 3, and S2). (a) Distributions of red-shifts ($\Delta E = E_{11} - E_{band}$) for (7,5) $E_{11}^{*}$, (7,5) $E_{11}^{**}$, and the (7,6) $X_1$ sideband relative to the parent $E_{11}$ transition of the same chirality. The gray shaded region (130–145 meV) marks the intrinsic $X_1$ phonon sideband window [13, 14] (observed at ~135 meV in pristine (7,5), Fig. 1). (b) Peak-wavelength distributions of (7,5) and (7,6) $E_{11}$. Vertical axes give the percentage of all mapped pixels per bin; legends indicate the overall detection fraction (amplitude > $5\sigma$).

Figure 4b shows the corresponding $E_{11}$ peak-position distributions. The (7,5) $E_{11}$ transition is tightly clustered at 1047–1053 nm (10–90% range, detected in 95% of pixels), confirming a uniform local dielectric environment across the gold substrate; thus, the ~27 meV (10–90%) spread in $\Delta E$ for $E_{11}^{*}$ and ~28 meV spread for $E_{11}^{**}$ in Fig. 4a reflect local structural and electrostatic variations at the defect sites rather than parent $E_{11}$ fluctuations. Meanwhile, (7,6) $E_{11}$ forms a completely separated, broader distribution at 1129–1148 nm (~90 meV below (7,5) $E_{11}$, detected in 73% of pixels), so that the two chiralities are clearly distinguished wherever (7,6) is detected. (The pile-up at 1125 nm, 6% of the (7,6) fits, reflects the lower fit boundary for weak (7,6) signals.)

To connect the mapped intensity ratios directly to the photophysics of exciton trapping, we analyze steady-state population transfer from mobile $E_{11}$ excitons into a deep $sp^3$ trap ($\Delta E \approx 144–186$ meV $\gg k_BT \approx 26$ meV at 300 K, so that thermal detrapping is strongly suppressed). The steady-state ratio of integrated defect emission ($S_{def}$) to parent $E_{11}$ emission ($S_{E11}$) is governed by:

$$R_{def} = \frac{S_{def}}{S_{E_{11}}} = \frac{\Phi_{def}}{\Phi_{11}} \cdot \frac{k_{trap}}{k_{11}} = \frac{\Phi_{def}}{\Phi_{11}} \cdot \frac{\eta_{trap}}{1 - \eta_{trap}} \qquad (4)$$

where $k_{11}$ is the total (radiative and nonradiative) decay rate of free $E_{11}$ excitons in the absence of trapping, $k_{trap}$ is the effective trapping rate into the defect state, $\eta_{trap} = k_{trap} / (k_{11} + k_{trap})$ is the exciton trapping efficiency, and $\Phi_{def} / \Phi_{11}$ is the ratio of the emission quantum yields of the localized and free excitons (the brightening factor). Eq. (4) assumes that the defect state is populated only by trapping of mobile $E_{11}$ excitons and that both bands originate from the same nanotubes within the focus. Because the fitted $E_{11}^{*}$ band includes the underlying intrinsic (7,5) $X_1$ sideband ($R_{X1} = S_{X1} / S_{E11} \approx 0.05$ from the pristine reference spectra), the sideband-corrected defect ratio ($R_{corr}^{*}$) and fractional defect emission ($f_{def}$) are defined as:

$$R_{corr}^{*} = \frac{S_{fit}^{*}}{S_{E_{11}}} - R_{X_1}, \qquad f_{def} = \frac{R_{corr}}{1 + R_{corr}} \qquad (5)$$

where $R_{corr} = R_{corr}^{*}$ for $E_{11}^{*}$ and $R_{corr} = S_{fit}^{**} / S_{E11}$ for $E_{11}^{**}$ (where the intrinsic background is only ~1%). Applying Eq. (5) to the isolated $E_{11}^{*}$ emitter at Spot i (Fig. 3c; $S_{fit}^{*}/S_{E11} \approx 4.6$, $R_{X1} \approx 0.05$) yields $R_{corr}^{*} \approx 4.6$ and $f_{def} \approx 0.82$ (82%), quantitatively reflecting efficient trapping and radiative brightening directly on gold.

Synthesizing our statistical boundaries and trapping metrics yields a four-regime spectroscopic classification and screening criterion (Table 1) directly applicable to automated μ-PL mapping of functionalized SWCNT samples. Because the pristine $X_1$ level is 0.04–0.06 of $S_{E11}$, the $E_{11}^{*}$-based threshold is set at $S_{fit}^{*}/S_{E11} > 0.15$, about three times this level. In the large-area map, 87% of pixels meet the functionalization criterion of regime 3: 76% through $E_{11}^{**}$ and 55% through $E_{11}^{*}$.

**Table 1.** Spectroscopic classification and quantitative screening criteria for aryl-functionalized (7,5) SWCNTs derived from 6,536 decomposed μ-PL spectra on gold. Ratios are integrated band areas relative to $S_{E11}$; A is the fitted peak amplitude and $\sigma$ the spectral noise level.

| Regime | Criterion | Interpretation |
| --- | --- | --- |
| 1. No confirmed functionalization | $S_{fit}^{*}/S_{E11} \leq 0.15$ and $S_{fit}^{**}/S_{E11} \leq 0.05$ | Within the intrinsic $X_1$ level of pristine (7,5) |

| Regime | Criterion | Interpretation |
| --- | --- | --- |
| 2. (7,6)-dominated site | $A_{(7,6)} > A_{(7,5)}$ | Co-species; its $X_1$ sideband (~1306 nm) must be fitted to avoid a false $E_{11}^{**}$ |
| 3. Functionalized (7,5) | $S_{fit}^{**}/S_{E11} > 0.05$ or $S_{fit}^{*}/S_{E11} > 0.15$ | Covalent $sp^3$ defects; $E_{11}^{**}/E_{11}^{*}$ ratio varies locally |
| 4. Candidate isolated quantum emitter | Regime 3 with one narrow defect band ($\Gamma_{def} \lesssim 30$ meV), $R_{corr} > 1$, $A_{(7,6)} < 5\sigma$ | Efficient exciton trapping at an isolated defect; target for $g^{(2)}$ measurements |

# 4. Conclusions

Spatially resolved scanning μ-PL mapping combined with constrained pseudo-Voigt spectral decomposition across 6,536 spectra reveals pronounced microscale heterogeneity of defect binding configurations and optical response in 4-nitrophenyl-functionalized (7,5) SWCNTs deposited on gold. Although synthesized under uniform wet-chemical conditions, the two resolved covalent defect states $E_{11}^{*}$ (median red-shift $\Delta E = 144$ meV, 10–90% range 130–157 meV) and $E_{11}^{**}$ (median $\Delta E = 186$ meV, 173–201 meV) are spatially decoupled across micro-regions. While $E_{11}^{*}$ dominates globally (total $E_{11}^{**}/E_{11}^{*}$ intensity $\approx 0.64$), local hotspots exhibit pure $E_{11}^{*}$, pure $E_{11}^{**}$, or inverted $E_{11}^{**}/E_{11}^{*}$ ratios up to ~1.6, indicating that distinct covalent $sp^3$ binding configurations form heterogeneously on the (7,5) carbon lattice rather than in a fixed stoichiometric proportion.

Statistical benchmarking against a pristine (7,5) reference and the spatially separated (7,6) co-species ($E_{11}$ at 1129–1148 nm and its $X_1$ sideband at $\Delta E \approx 139$ meV) defines spectroscopic assignment boundaries. Because 47% of detected $E_{11}^{*}$ shifts overlap the intrinsic $X_1$ phonon sideband window (130–145 meV), peak energy alone cannot confirm $E_{11}^{*}$ functionalization; confirmation requires $S_{fit}^{*}/S_{E11}$ to exceed the pristine $X_1$ level (0.04–0.06), for which we use a threshold of 0.15, about three times this level. Conversely, the deeper $E_{11}^{**}$ trap lies entirely outside the $X_1$ window and serves as a robust structural marker of covalent functionalization when it exceeds ~5% of $S_{E11}$.

By combining steady-state exciton trapping analysis ($R_{corr}$ and fractional defect emission $f_{def}$) with chirality purity ($A_{(7,6)} < 5\sigma$), single-configuration selectivity, and narrow linewidth ($\Gamma_{def} \lesssim 30$ meV), we establish a four-regime classification and transferable screening criterion (Table 1). Applying this protocol to low-density regions isolates an individual (7,5) defect emitter on gold exhibiting a single $E_{11}^{*}$ band at 1197.8 nm (FWHM = 25 meV) with $R_{corr}^{*} \approx 4.6$ ($f_{def} \approx 82\%$). This quantitative methodology links local defect binding configuration to exciton trapping efficiency and provides a reliable pre-selection protocol for integrating functionalized SWCNT emitters into room-temperature NIR photonic and plasmonic devices.

## Acknowledgements

This work was supported by the Russian Science Foundation (project No. 25-43-02217). Z. Huang and A. Chernov acknowledge the support from Shanghai Sci-tech Co-research Program (grant no. 26HB2719300).

# Supplementary Information

Figure S1 compares PL spectra of the pristine (7,5) dispersion obtained by ATPE and the f-(7,5) dispersion in PFO/toluene used for drop-casting, each normalized to the (7,5) $E_{11}$ maximum. The f-(7,5) dispersion exhibits a dominant $E_{11}^{*}$ defect band at ~1200 nm ($\Delta E \approx 155$ meV below $E_{11}$ at 1043 nm) with a peak intensity ~3 times that of $E_{11}$, confirming efficient $sp^3$ functionalization prior to deposition. The pristine reference shows only the $E_{11}$ band at 1049 nm without a distinct defect band. The small difference in $E_{11}$ position between the two dispersions reflects their different dielectric environments (aqueous surfactant versus PFO/toluene).

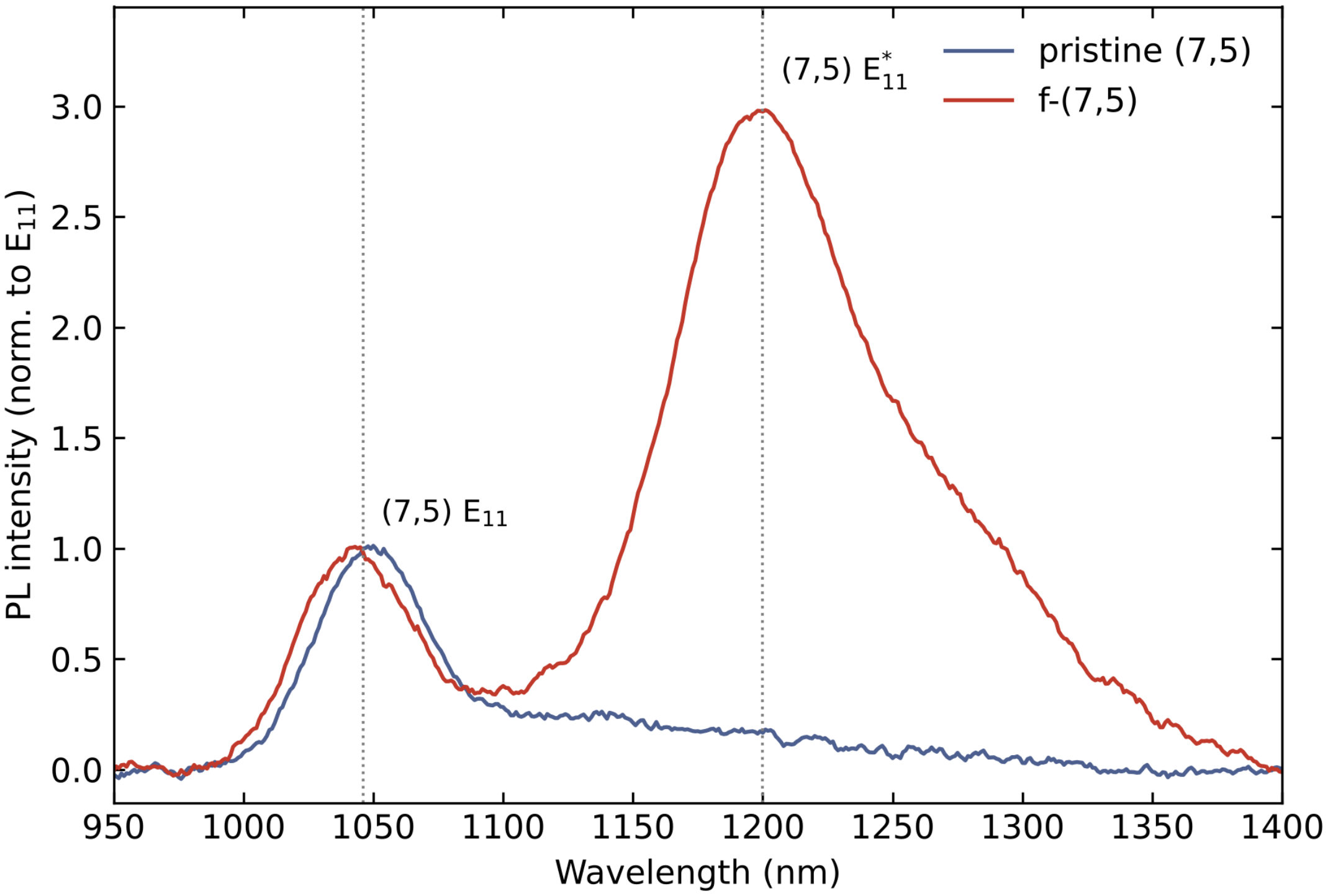

**Figure S1.** Room-temperature PL spectra of the pristine (7,5) (blue) and f-(7,5) (red) dispersions, normalized to the (7,5) $E_{11}$ maximum. Dotted lines mark the (7,5) $E_{11}$ and $E_{11}^{*}$ bands.

Figure S2 shows a scanning μ-PL map ($6 \times 6$ $\mu m^2$, 0.3 μm step, 441 spectra) of a denser region of the f-(7,5) sample on gold. It captures both a bright f-(7,5) cluster exhibiting $E_{11}^{*}$ and $E_{11}^{**}$ defect bands (Spot i) and a (7,6)-dominated spot (Spot ii) whose spectrum also displays the intrinsic $X_1$ phonon sideband of (7,6) near 1333 nm. At such strongly (7,6)-dominated pixels, the red wing of (7,6) $E_{11}$ is described by the (7,6) shoulder component; nevertheless, the weak (7,5) defect bands remain poorly constrained under the intense (7,6) emission, and their fitted areas at such pixels are uncertain.

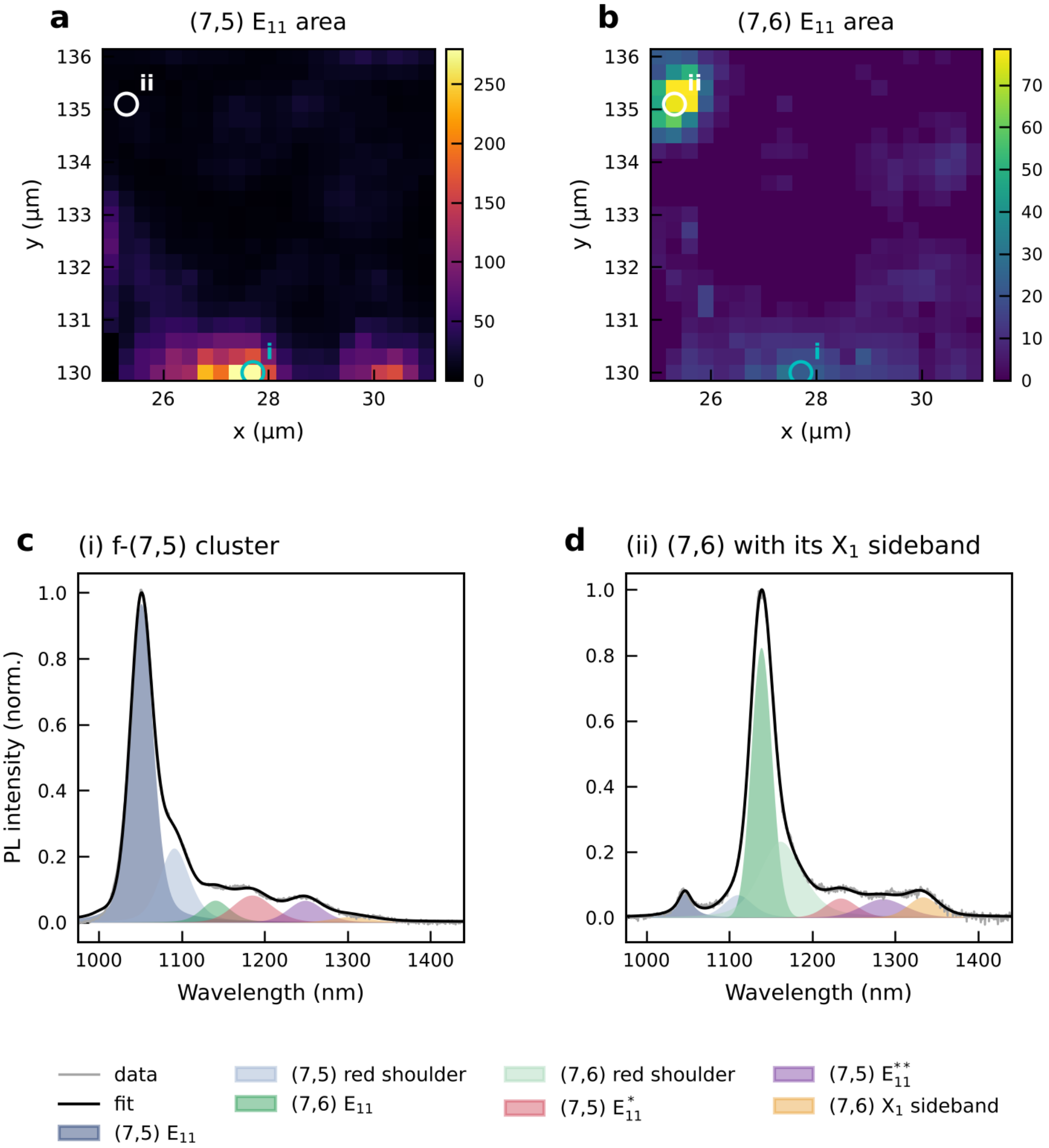

**Figure S2.** Scanning μ-PL map of a dense region of f-(7,5) on gold (6 × 6 $\mu m^2$, 0.3 μm step, 441 spectra). (a, b) Integrated areas of (7,5) $E_{11}$ and (7,6) $E_{11}$. (c, d) Pseudo-Voigt spectral decompositions of the marked sites: (i) a bright f-(7,5) cluster displaying both $E_{11}^{*}$ and $E_{11}^{**}$ defect bands; (ii) a (7,6)-dominated spot exhibiting its intrinsic $X_1$ phonon sideband near 1333 nm.

**Table S1.** Summary of fitted spectral parameters across the three mapped f-(7,5) regions: median peak wavelength (nm), median energy shift $\Delta E$ relative to the parent $E_{11}$ transition of the same chirality (meV, in parentheses), and detection fraction across mapped pixels (amplitude $> 5\sigma$).

| Band | Large-area map (Fig. 2) | Low-density region (Fig. 3) | Dense region (Fig. S2) |
| --- | --- | --- | --- |
| Spectra | 5041 | 1054 | 441 |
| (7,5) $E_{11}$ | 1050; 100% | 1047; 68% | 1048; 99% |
| (7,5) $E_{11}^{*}$ | 1196 (144); 93% | 1189 (139); 5% | 1193 (142); 62% |
| (7,5) $E_{11}^{**}$ | 1247 (186); 84% | 1250 (188); 2.5% | 1247 (187); 40% |
| (7,6) $E_{11}$ | 1139; 88% | 1141; 9% | 1136; 51% |

| Band | Large-area map (Fig. 2) | Low-density region (Fig. 3) | Dense region (Fig. S2) |
| --- | --- | --- | --- |
| (7,6) $X_1$ sideband | 1306 (139); 45% | 1303 (142); <1% | 1308 (144); 12% |